\documentclass[%
 reprint,
 amsmath,amssymb,
 aps,
]{revtex4-2}

\usepackage{graphicx}% Include figure files
\usepackage{hyperref}
\usepackage{braket}
\usepackage{dcolumn}% Align table columns on decimal point
\usepackage{bm}% bold math
\begin{document}

\preprint{APS/123-QED}

\title{Optimal Topology Transitions in Microlattice Heat Sinks}

\author{Saksham Sharma}
\affiliation{Lynn Booth and Kent Kresa Department of Aerospace,  California Institute of Technology, 1200 E. California Blvd, Pasadena, CA 91125} 
%\normalsize {University of \text{Ca}mbridge,

%\normalsize{$^{2}$Another Unknown Address, Palookaville, ST 99999, USA}\\


\begin{abstract}
We study how microlattice based unit cell topologies balance trade-off between cooling efficiency and pumping cost in heat sinks relevant to industrial thermal energy management. Sensitivity analysis of optimal topology transition bands (introduced here as Type-I and Type-II) reveals three regimes where marginal background cooling costs govern whether accompanying topology improves or worsens the power usage effectiveness of the heat sink. To establish this, we first construct a graph-based analytical framework to solve the underlying thermal conduction-convection problem without fluid flow, using Steklov operator which couple harmonic modes between spherical junctions and cylindrical struts. This modal analytical approach reveals that the convective heat coefficient exerts an order of magnitude greater influence on the unit cell temperature field in comparison to the thermal conductivity for the spherical junctions (when scaled w.r.t. struts). We couple this framework with Darcy-Forchheimer fluid flow model to identify optimal lattice topology by minimizing the average temperature of base struts and pumping cost for a fixed power input. In doing so, we identify two regimes of optimal topology transitions, Type-I and Type-II bands, wherein the former is nearly an order of magnitude more sensitive than latter w.r.t. change in background convection coefficient. We finish by demonstrating utility of these regimes in a data center, where the comparison between marginal background cooling cost and Type-I and Type-II (pumping cost) sensitivities leads to three regimes: optimal topologies of unit cells in each either favoring or opposing the improvement of power usage effectiveness of the accompanying heat sink system in a data center.           

\end{abstract}

\maketitle

\noindent In industrial R\&D sectors as diverse as data centers, space missions, and battery manufacturing, innovations in thermal energy management are key to balancing the trade-off between cost and efficiency. A standard industrial system to optimize such a trade-off consists of a heat sink attached to a thermal interface material underneath, impaled by heat pipes (which allows the coolant fluid to interact with wick lining through capillary action), and surrounded by electric fans. Though this system is effectively a multi-physics (thermal conduction-convection and fluid flow) coupling problem, it is the \textit{heat sink} itself that remains a bottleneck in our understanding of the suitable route to net cost-energy optimization, owing to 60-70\% volume fraction of the total system volume and geometry-induced influence on the input fan power that it incurs (see p.6 in~\cite{drofenik2007sub}). \newline  

\begin{figure}
 \centering
\includegraphics[width=1.0\linewidth]{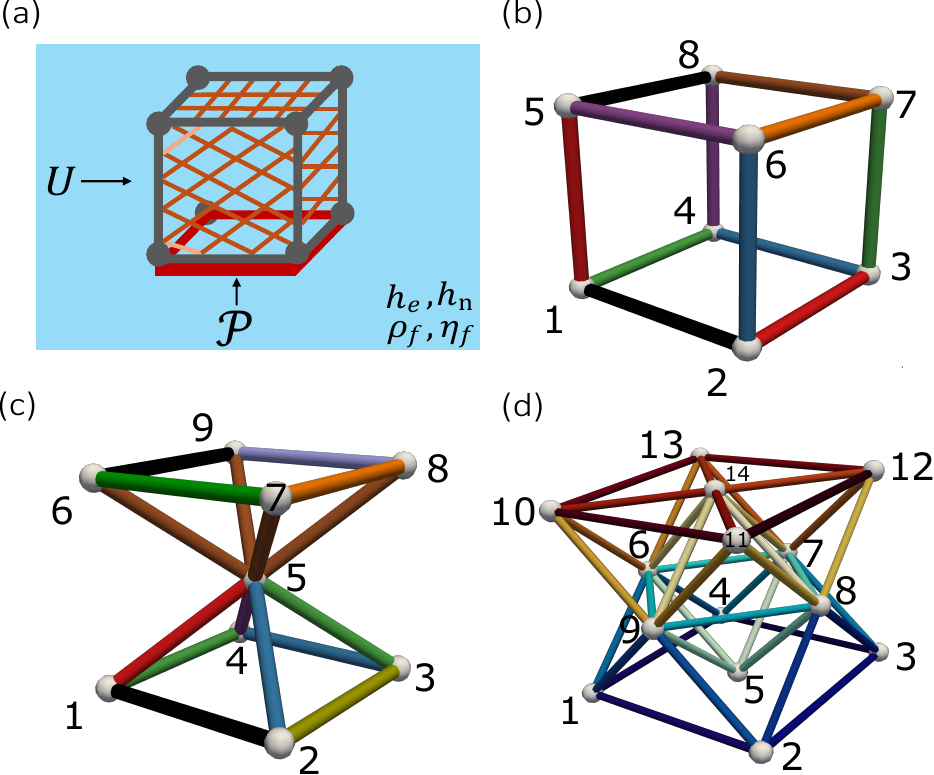}
\caption[]{The micro-lattice heat sink system considered in this work symmetric around the vertical mid-axis. (a) A cubic unit cell built from a particular topology (light orange struts) sitting on a square hot plate (red) and convecting the heat outwards to an ambient fluid (blue), (b-d) a topological cubic unit cell with $N$ spherical junctions and $M$ cylindrical struts: (b) topology - simple, $N=8, M= 12$; (c) topology - body-centered, $N=9, M = 16$; (d) topology - octet, $N=14, M= 40$. Different colors for struts are used to ease the 3D visualization. Ambient fluid density $\rho_{f}$, viscosity $\eta_{f}$, convective coefficients $h_{e}$ for struts and $h_{n}$ for junctions.} 

\label{fig:fig0}    
\end{figure}

\noindent The simplest heat sink system consists of a lattice interspersed in an ambient fluid and placed on top of a base plate in an orientation shown in Fig.~\ref{fig:fig0} (a). For a lattice built from non-hollow struts, there is a study that draws the influence of geometrical parameters (relative densities for: gyroid lattice \cite{dassi2024gyroid}; TPMS lattice \cite{attarzadeh2021design}; Kelvin lattice \cite{pelanconi2021application}) on its thermal performance, which is found to be governed by heat exchange and pressure drop through the ambient fluid. To discover \textit{la route} to attain a globally optimal state, an optimization procedure based on Surface Response Method is being suggested for a porous lattice structure, by identifying lattice strut thickness $d$ and inlet fluid velocity $U$ as the two key design variables \cite{lebaal2022conjugate}. \newline         

\noindent Amongst a wide array of such design variables for the heat sink system, we mention a few studied in the literature, over the past ten years. Garimella \textit{et al.} \cite{son2017design} considered periodic lattice with cylindrical struts (lattice-frame material) of constant radius and observed in their (tetrahedral) unit cell simulations that for Reynolds number $Re$ between 200 and 1000, the least ($75\%$) porous sample exhibits the highest thermal efficiency index (defined by $Nu/f^{1/3}$ where $Nu$ is the Nusselt number and $f$ is the friction factor). Dixit \textit{et al.} \cite{dixit2022high} found that a gyroid unit cell based heat exchanger (with liquid-filled struts surrounded by ambient liquid; \textit{i.e.}, liquid-liquid heat exchanger) is 55\% more thermally effective than a counter-flow heat exchanger with rectangular cross-sectional duct, and the same inlet flow area (for hot fluid with $Re \sim 10-40$), same wall thickness, and same heat transfer area. Wong \textit{et al.} designed Rhombi-Octet unit cell based ordered lattice (with air-filled struts) using Selective Laser Melting and found that the $Nu$ for two commercial variants of this lattice is consistently (2.5 - 3 times) higher than for a fin-and-tube, cross-flow heat exchanger \cite{ho2020additively}. Witnessing these experiments, Lai \textit{et al.} developed a parametric model encompassing grid, vintile, star, tesseract, X, diamond, octet, honeycomb unit cells with liquid-filled struts and surrounded by external gas. By deploying volume-of-fluid based CFD simulations, the authors found that increasing the relative density increases the pressure of the fluid, leading to an increase in temperature and velocity of the outlet fluid (the star lattice exhibits the highest heat exchanger efficiency) \cite{lai2021analysis}. \newline

\noindent Here we communicate on a theoretical investigation at the micro-lattice level of a unit-cell based heat sink. By writing the unit cell topology in a graph embedded with cylindrical struts on edges and spherical junctions on vertices, we are able to find the modal-analytical solution to the underlying conduction-convection problem using the Steklov coupling operator (which couples cylindrical and spherical harmonics) and extend it later to the case of a unidirectional fluid flow. In industries, heat sinks comprising different topological lattices are manufactured with multifunctionality as a core feature. This Letter is partly motivated by such experimental investigations on micro-lattice, cross-flow heat exchangers, which are typically scalable and faster in fabrication, superior in thermal performance, and amenable to multi-objective, cost and energy optimization techniques  \cite{maloney2012multifunctional}. However, we differ slightly in our approach here. We choose three often used topologies - simple cubic, BCC, and octet (Fig. \ref{fig:fig0} (b-d)) - for a unit cell, and use the modal-analytical solution explicitly for each of these topologies to study the sensitivity of cross-section averaged temperature field to size of spherical junctions and cylindrical struts (the former confers more sensitivity to the temperature field across the microlattice than the latter). Next, we use Darcy-Forchheimer fluid flow model and couple this our thermal model mentioned above, to define an optimization task as follows: out of a family of 4698 periodic lattices formed by connecting 15 vertices (eight corner, six face-centered, and one face-centered), which particular lattice topology has the least average temperature in its base, given a fixed power input? We answer this by studying the variation of cooling efficiency and pumping cost w.r.t. change in the background heat coefficient $h_{\mathrm{bg}}$ values. In doing so, we identify two bands, Type-I and Type-II, of the most optimal topology transitions, such that the ratio of sensitivity (w.r.t. background convective coefficient) of Type-II to Type-I is 8 times lower for cooling efficiency and 32 times lower for pumping cost. The utility of these bands is discussed for a data center where the magnitude of background cooling cost in comparison with Type-I and Type-II sensitivity values for pumping cost leads to three regimes: as the background cost increases, accompanying optimal topologies transition uniformly from improving to worsening the power usage effectiveness for the data center. \newline

\noindent Fig.~\ref{fig:fig0}(a) describes the heat sink system considered in this work: a (micro)lattice placed atop hot (hollow) plate which is then given a fixed power input $\mathcal{P}$ and subjected to ambient fluid flow velocity $\mathbf{U} = U \,  \hat{x}$. The three topologies used in this work are shown in Fig.~\ref{fig:fig0}(b-d). $M=12$ struts for the simple cubic topology are divided into three subgroups: horizontal-base, mid-vertical, and horizontal-top struts canonically denoted by $\ket{1}\ket{2}$, $\ket{1}\ket{5}$, and $\ket{5}\ket{6}$, respectively. Similarly, $M=16$ struts for BCC topology are divided into four subgroups denoted by $\ket{1}\ket{2}$, $\ket{1}\ket{5}$, and $\ket{5}\ket{6}$, and $\ket{6}\ket{7}$ (see Fig.~\ref{fig:fig0}(b)). Octet topology has the largest $M=40$ struts divided into $\ket{1}\ket{2}$, $\ket{1}\ket{6}$, $\ket{5}\ket{6}$, $\ket{6}\ket{7}$, $\ket{6}\ket{14}$, $\ket{6}\ket{10}$, $\ket{10}\ket{14}$, and $\ket{10}\ket{11}$ subgroups respectively (see Fig.~\ref{fig:fig0}(c)). Each of the subgroup contains three more struts, totaling four which are all uniaxially symmetric (for e.g., the BCC subgroup $\ket{1}\ket{5}$ contains $\ket{1}\ket{5}, \ket{2}\ket{5}, \ket{3}\ket{5}, \ket{4}\ket{5}$ struts). \newline          

The uniaxial lattice comprising solid struts and ambient fluid set to $U=0$, is described as a graph $\mathcal{G}=(\mathcal{V},\mathcal{E})$ of spherical junctions $\mathcal{V}$ at which the struts $\mathcal{E}$ intersect; the struts $\mathcal{E}_{Q} \subset \mathcal{E}$ receive prescribed power input from the base (distributing equally to struts (and junction, for octet) in the base because of uniaxial symmetry). For cylindrical struts with radius $R$ and thermal conductivity $k_s$, junctions with radius $a$ (such that $R \leq a$ and $l_{e}>0$), thermal conductivity $k_n$, and centre denoted by $\textbf{c}_p$, let us define for an edge $e=(p,q)$ the parameters 

\begin{equation}
    d_{pq}= \lvert \textbf{c}_{q} - \textbf{c}_{p} \rvert, \quad  \hat{\textbf{n}}_{pq}=\frac{\textbf{c}_q - \textbf{c}_p}{d_{pq}} , \quad l_e = d_{pq} - 2a 
\end{equation}
where $\hat{\textbf{n}}_{pq}$ denotes the axial unit vector along strut $e$; cylindrical coordinates $(s,r,\phi)$ with $s \in [0,l_e], \,  r \in [0,R], \,  \phi \in [0,2\pi]$ describe strut $e$. The excess temperature is denoted by $\theta = T - T_{\infty}$ where $T_{\infty}$ is the ambient fluid temperature, $h_{e}$ and $h_{n}$ are the convective heat coefficients at the strut-air and junction-air interfaces respectively. The total prescribed power is $\mathcal{P} = \sum_{e \in \mathcal{E}_{Q}} \mathcal{P}_{e}$ such that for each prescribed strut with assigned power $\mathcal{P}_{e}$, the rate of volumetric heat sourcing is given by $\frac{\mathcal{P}_{e}}{\pi R^2 l_e}$ (which is zero for a non-prescribed (free) strut).\newline
\noindent \textit{Non-dimensionalization.} For a cubic unit cell with length scale $L$ and temperature scale $\Delta T_{*}=\frac{\mathcal{P}}{k_{s}L}$, we define the following dimensionless quantities: $\textbf{x}^{*}=\frac{\textbf{x}}{L}$, $s^{*}=\frac{s}{L}$, $\Theta^{*}=\frac{T-T_{\infty}}{\Delta T_{*}}$, $\epsilon = \frac{R}{L}$, $\alpha = \frac{a}{L}$, $K=\frac{k_n}{k_s}$, $\lambda_{e}=\frac{l_e}{L}$. The numerology for the competition between characteristic internal conduction resistance and external convection resistance is given by their ratio, defined as the Biot number for the strut ($Bi_{e}=\frac{h_{e} R}{k_{s}}$) and the junction ($Bi_{n}=\frac{h_{n} a}{k_{n}}$). \newline
\noindent \textit{Governing equations.} The conduction-convection equations in dimensionless variables are given by
\begin{equation}\label{eq:cond-conv_struts}
    \nabla_{*}^{2} \Theta_{e} + \frac{\mathcal{P}_{e}}{\pi \epsilon^2 \lambda_{e}\mathcal{P}}=0, \quad - \partial_{r^*} \Theta_{e} \rvert_{r^*=\epsilon} = \frac{Bi_{e}}{\epsilon} \Theta_{e} \rvert_{r^* = \epsilon}
\end{equation}
(where $\mathcal{P}_{e}$ is zero for free struts) for the struts 
\begin{equation}\label{eq:cond-conv_junctions}
    \nabla_{*}^{2} \Theta_{p} =0, \quad - \partial_{r^*} \Theta_{p} \rvert_{r^*=\epsilon} = \frac{Bi_{n}}{\alpha} \Theta_{p} \rvert_{r^* = \alpha}
\end{equation}
for the junctions. \newline
\noindent \textit{Solution inside struts.}
For the free strut $e$, the dimensional form of conduction-convection equations are given by 
\begin{subequations}
\label{eq:cond_conv}
    \begin{align}
        \frac{\partial^2 \theta_e}{\partial s^2} + \frac{1}{r}\frac{\partial}{\partial r} \left( r \frac{\partial \theta_e}{\partial r} \right) + \frac{1}{r^2} \frac{\partial^2 \theta_e}{\partial \phi^2}= 0 \\ 
        -k_s \frac{\partial \theta_e}{\partial r}(s,R,\phi) = h_e \theta_e (s,R,\phi) 
    \end{align}
\end{subequations}
which upon separation of variables $\theta_{e} (s,r,\phi) = X(s) \mathcal{R}(r) \Phi (\phi)$ in Eq. \eqref{eq:cond_conv}(a) yields
\begin{equation}
    (r\mathcal{R'})' + \left(\lambda^2 r - \frac{m^2}{r}\right) \mathcal{R} = 0
\end{equation}

\begin{figure}[b]
 \centering
\includegraphics[width=1.0\linewidth]{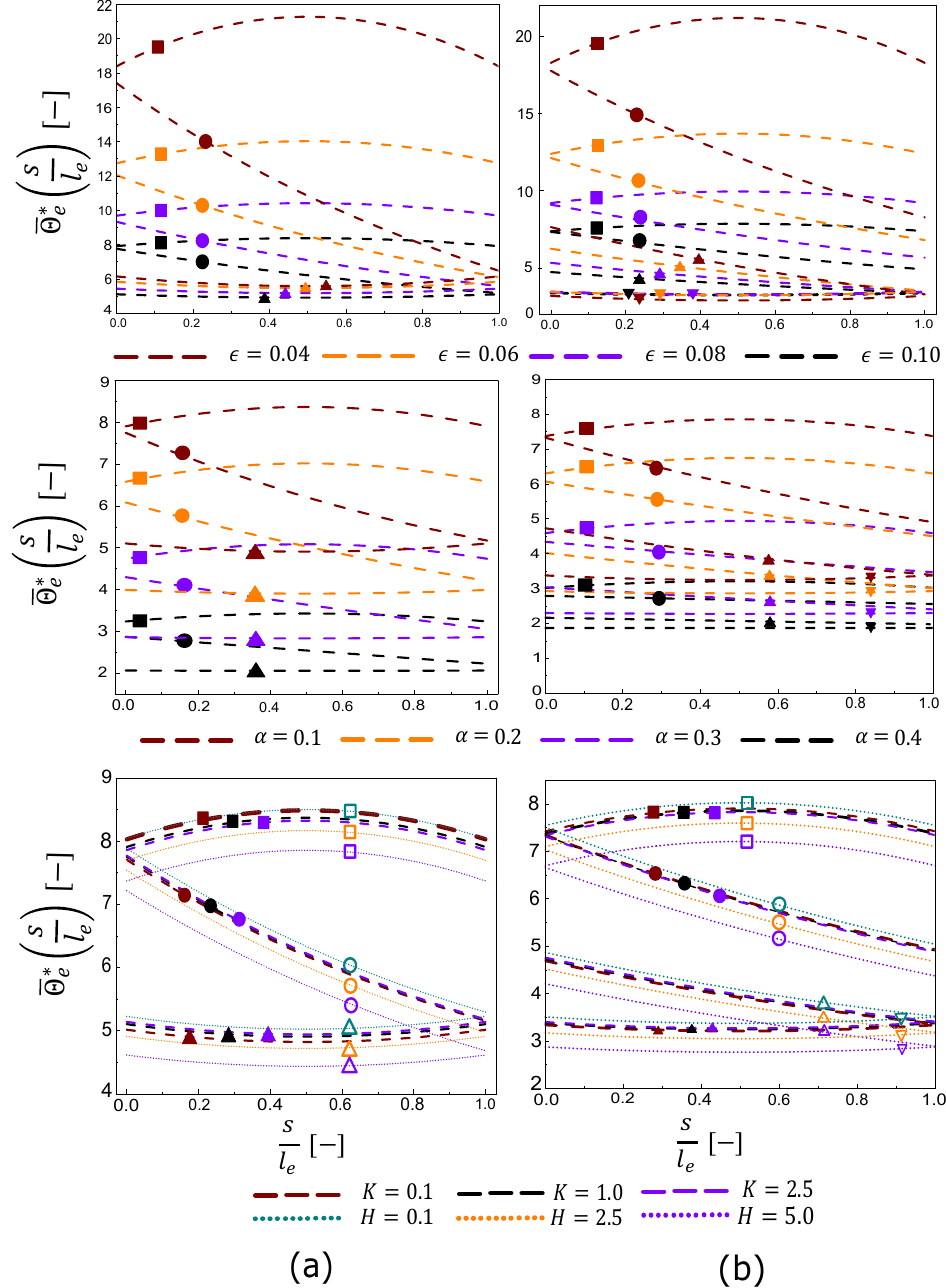}
\caption[]{Plots showing the variation of cross-sectional averaged dimensionless $\bar{\Theta}^{*}(s/l_e)$ against the dimensionless length $s/l_e$ along the strut $e$ where dashed lines show our model results and symbol on each line refers to the corresponding strut subgroup. (a) Simple cubic (square: $\ket{1}\ket{2}$, circle: $\ket{1}\ket{5}$; triangle: $\ket{1}\ket{5}$ strut subgroups) and (b) BCC (square: $\ket{1}\ket{2}$, circle: $\ket{1}\ket{5}$; triangle: $\ket{5}\ket{6}$; inverted triangle: $\ket{6}\ket{7}$ strut subgroups). Hollow symbols vis à vis dotted lines for plots in third row aid in visualization. $K=k_{n}/k_{e}, H=h_{n}/h_{e}$.} 
\label{fig:fig1}    
\end{figure} 
\noindent which is Bessel's differential equation of order $m$ with its general solution given by $\mathcal{R}(r)= C_1 J_m (\lambda r) + C_2 Y_m (\lambda r)$. At $r \to 0$, $Y_m (\lambda r)$ is singular ($ \pm \infty$), hence substituting $C_2=0$ gives the final solution $\mathcal{R}(r) = J_m (\lambda r)$. Using separation of variables in Eq. \eqref{eq:cond_conv}(b) gives $\lambda J'_m(\lambda R) + \frac{h_e}{k_s} J_m (\lambda R) = 0 $ which is non-dimensionalized using eigenvalue $x_{mn}=\lambda_{mn}R$ to obtain
\begin{equation}
    x_{mn}J'_{m}(x_{mn}) + Bi_{e}J_{m}(x_{mn}) = 0
\end{equation}

\noindent Treating each of the differential equations involving $s$, $r$, $\phi$ independently and carrying out the analysis detailed in Supplementary Sec. 1A gives the expression 
\begin{equation}
    X_{\mu}(s)= p_{\mu} + (f_{p}-p_{\mu}) \frac{\sinh{\lambda_{\mu} (l_{e} - s)}}{\sinh{\lambda_{\mu}l_{e}}} + (f_{q}-p_{\mu}) \frac{\sinh{\lambda_{\mu} s}}{\sinh{\lambda_{\mu} l_{e}}}
\end{equation}
where $p_{\mu}= \frac{P_e}{k_s \pi R^2 l_e} \frac{I_{\mu}}{G_{\mu}\lambda_{\mu}^{2}}$
for a prescribed strut with power $\mathcal{P}_{e}$, $f_{p}$ and $f_{q}$ are temperatures of $p$ and $q$ respectively, and $G_{\mu}$ is a normalization term. For a free strut, the expression simplifies further as $p_{\mu}=0$ (see Eq. 4 in Supplementary). \newline
\noindent \textit{Solution inside junctions.}
For a junction $p$ with centre $\textbf{c}_{p}$, define $\Omega = \frac{\textbf{x} - \textbf{c}_{p}}{\lvert \textbf{x} - \textbf{c}_{p} \rvert}$, such that the solution to $\nabla^2 \theta_p =  0$ for $0<\rho<a$ is given by
\begin{equation}\label{eq:theta_p}
    \theta_{p}(\rho, \Omega) = \Sigma_{l=0}^{l=\infty} \Sigma_{m=-l}^{m=+l} A_{p,lm} \left(\frac{\rho}{a}\right)^{l} Y_{lm}(\Omega) 
\end{equation}

\noindent At the surface of junction $\rho=a$, $\theta_{p}(a,\Omega)$ is given by $ \Sigma_{l=0}^{l=\infty} \Sigma_{m=-l}^{m=+l} A_{p,lm} Y_{lm}(\Omega)$, which can be truncated to a maximum degree $l_{\textrm{max}}$, such that $(l_{\textrm{max}}+1)^2$ discrete coefficients are collected in a column vector $\textbf{a}_{p}$ and corresponding (real, orthonormal) spherical harmonic functions in a basis vector $\textbf{Y}(\Omega)$, to rewrite the solution as $\theta_{p}(\textbf{a}, \Omega)= \textbf{Y}(\Omega)^{T} \textbf{a}_{p}$. The final operator $\textbf{D}_{p}=\textbf{K}_{p}^{int}+\textbf{H}_{p}^{exp}$ which combines the effects of internal conduction and external heat exchange with struts and ambient fluid, for a junction, is derived in Supplementary Section 1B. \newline
\noindent \textit{Strut-junction coupling.}
The cross-section of a cylindrical strut (a flat 2D disk) is mapped to the surface of a unit sphere using 
\begin{equation}
    \Omega_{pe} (r,\phi)=\sqrt{1-(r/a)^2} \hat{n}_{pe} +  \frac{r}{a} (\cos{\phi} \hat{u}_{pe} + \sin{\phi} \hat{v}_{pe})
\end{equation}
which is a parametrization of a hemisphere expressed using the radial coordinate of a flat disk.
After the projection method based on Steklov coupling operator described in Supplementary Section 1C, we get
\begin{subequations}
\begin{align}
    P_{pe}= (G_{pe}^{W})^{-1} C_{pe}^{W}, f_{e} = P_{pe} a_{p} \\
    S_{e} = P^{T}_{pe}\alpha_{e}P_{pe} \\
    T_{e,pq} = P^{T}_{pe} \beta_{e} P_{qe} \\
    r_{ep} = P^{T}_{pe} d_{e}. 
\end{align}
\end{subequations}
where $\textbf{S}_{ep}$ is the contribution to the flux at junction $p$ from its own temperature field, $\textbf{T}_{e,pq}=\textbf{P}_{pe}^{T}\beta_{e}\textbf{P}_{qe}$ is the influence of junction $q$ temperature field observed at junction $p$, and $r_{ep}$ is the contribution of edge source to the spherical harmonic field in junction $p$. This gives us the transformed local edge equation as 
\begin{equation}
    \textbf{Q}_{ep}=\textbf{S}_{ep}a_{p} - \textbf{T}_{e,pq}a_{q}-\textbf{r}_{ep}
\end{equation}
 which holds true even when $p$ and $q$ are interchanged (for hollow struts filled with fluid, owing to local advection, this reciprocity would not hold true). \newline
\noindent \textit{Final set of equations.}
For an open node $p$, the final assembled equation is
\begin{equation}
    \left(D_{p} + \Sigma_{e \in \mathcal{E}(p)} S_{e,p} \right) a_{p} - \Sigma_{e \in \mathcal{E}(p)} T_{e,pq} a_{q} = \Sigma_{e \in \mathcal{E}_{Q}(p)} r_{e,p}
\end{equation}
where $D_{p}$ is the self-contribution from the spherical junction, $\Sigma_{ep}a_{p}$ is the self-conductance contribution from the incidence strut, $\Sigma T_{e,pq}\textbf{a}_{q}$ is the transferred heat flux from the neighbouring junctions, $\Sigma \textbf{r}_{ep}$ is the applied heat source on the incident source edge: this resulting balance is an analogue of Kirchhoff's conservation law for a thermal resistor network (see Sec. 2 in Supplementary for the origins of this in functional analysis). \newline 

\noindent We now give some example equations specific to a topology and a junction (using notation from Fig.~\ref{fig:fig0}). Junction $\ket{1}$ satisfies
\begin{equation}
\begin{split}
    (D_{\ket{1}} + S_{\ket{1}\ket{2},\ket{1}} + S_{\ket{1}\ket{4},\ket{1}} +  S_{\ket{1}\ket{5},\ket{1}})a_{\ket{1}} - T_{\ket{1}\ket{2},\ket{1}\ket{2}} \\a_{\ket{2}} -  T_{\ket{1}\ket{4},\ket{1}\ket{4}}a_{\ket{4}}  - T_{\ket{1}\ket{5},\ket{1}\ket{5}} a_{\ket{5}} \\ = r_{\ket{1}\ket{2},\ket{1}} + r_{\ket{1}\ket{4},\ket{1}} 
\end{split}    
\end{equation}
for simple cubic; 
\begin{equation}
\begin{split}
    (D_{\ket{1}} + S_{\ket{1}\ket{2},\ket{1}} + S_{\ket{1}\ket{4},\ket{1}} +  S_{\ket{1}\ket{9},\ket{1}})a_{\ket{1}} \\  - T_{\ket{1}\ket{2},\ket{1}\ket{2}}a_{\ket{2}}  -T_{\ket{1}\ket{4},\ket{1}\ket{4}}a_{\ket{4}} \\  -  T_{\ket{1}\ket{9},\ket{1}\ket{9}}a_{\ket{4}} =  r_{\ket{1}\ket{2},\ket{1}} + r_{\ket{1}\ket{4},\ket{1}} 
\end{split}    
\end{equation}
for BCC;
\begin{equation}
\begin{split}
    (D_{\ket{1}} + S_{\ket{1}\ket{2},\ket{1}} + S_{\ket{1}\ket{4},\ket{1}} + S_{\ket{1}\ket{6},\ket{1}} +   S_{\ket{1}\ket{9},\ket{1}})a_{\ket{1}} \\ - T_{\ket{1}\ket{2},\ket{1}\ket{2}}a_{\ket{2}}   - T_{\ket{1}\ket{4},\ket{1}\ket{4}}a_{\ket{4}}  - T_{\ket{1}\ket{6},\ket{1}\ket{6}}a_{\ket{6}} \\ -  T_{\ket{1}\ket{9},\ket{1}\ket{9}}a_{\ket{9}} =  r_{\ket{1}\ket{2},\ket{1}} + r_{\ket{1}\ket{4},\ket{1}} 
\end{split}    
\end{equation}
for an octet topology. \newline
\begin{figure}[b]
 \centering
\includegraphics[width=1.0\linewidth]{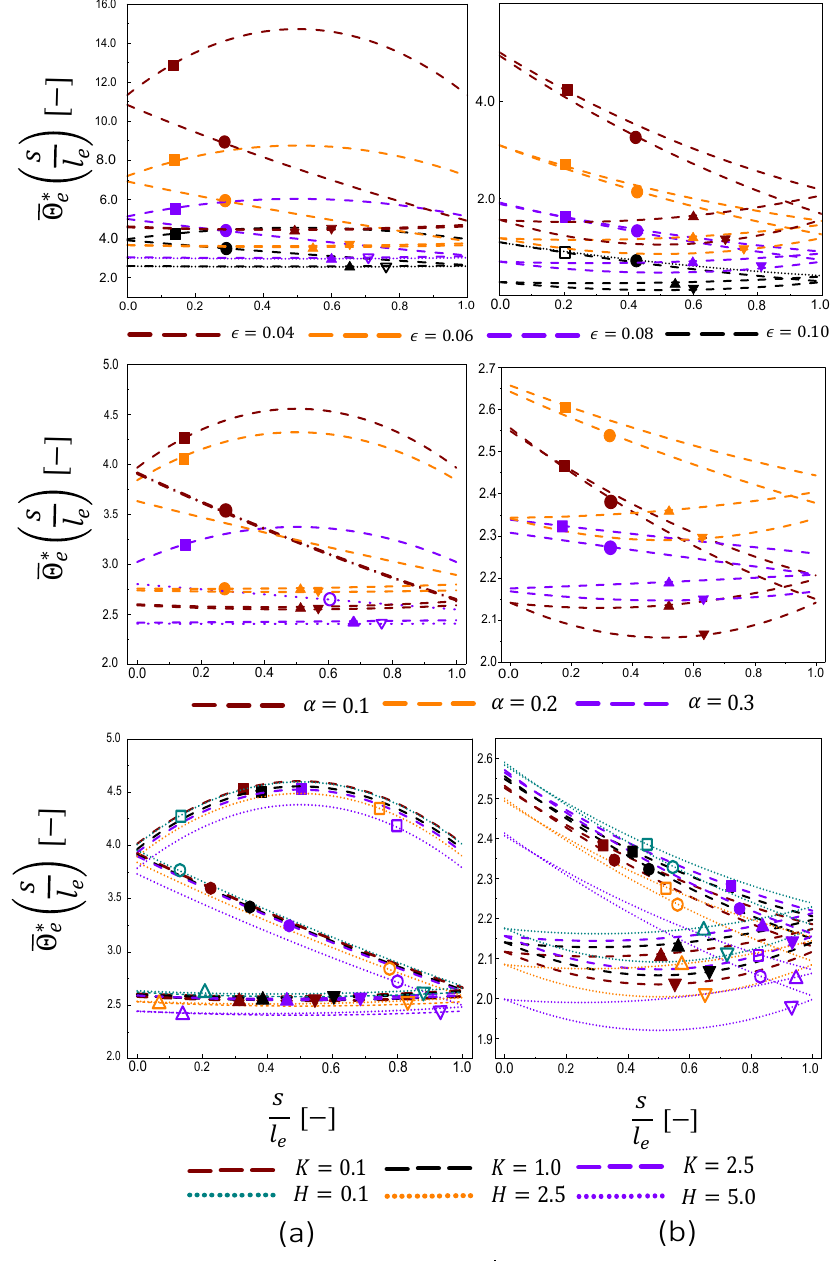}
\caption{Plots showing the variation of cross-sectional averaged dimensionless $\bar{\Theta}^{*}(s/l_e)$ against the dimensionless length $s/l_e$ along the strut $e$ where dashed lines show our model results and symbol on each line refers to the corresponding strut subgroup for octet topology. (a) Square: $\ket{1}\ket{2}$, circle: $\ket{1}\ket{6}$, triangle: $\ket{5}\ket{6}$, inverted triangle: $\ket{6}\ket{7}$ and (b) square: $\ket{6}\ket{14}$, circle: $\ket{6}\ket{10}$, triangle: $\ket{10}\ket{14}$, inverted triangle: $\ket{10}\ket{11}$ strut subgroups. $\alpha=0.1$ when $\epsilon$ is varied, $\epsilon=0.10$ when $\alpha$ is varied, and $\epsilon=\alpha=0.1$ when $K = k_{n}/k_{e}$ and $H = h_{n}/h_{e}$ are varied. Hollow symbols vis à vis dotted lines for plots in third row aid in visualization.} 
\label{fig:fig2}    
\end{figure} 

Fig.~\ref{fig:fig1} shows the variation of cross-section averaged dimensionless temperature $\bar{\Theta}^{*}(s/l_e)$ in a strut $e$ along its dimensionless length $s/l_e$ for (Fig.~\ref{fig:fig1}(a)) simple cubic and (Fig.~\ref{fig:fig1}(b)) BCC topologies. As $\epsilon$ decreases from 0.10 to 0.04, $\bar{\Theta}^{*}$ increases by a factor of 2.4 for the $\ket{1}\ket{2}$ strut subgroup, while this factor is 2.0 for $\ket{1}\ket{5}$ and 1.1 for $\ket{5}\ket{6}$ subgroup. For each 0.2 step decrease in $\epsilon$, the growth factor of $\bar{\Theta}^{*}$ increases by 1.23, 1.34, 1.47 for $\ket{1}\ket{2}$, 1.18, 1.25, 1.36 for $\ket{1}\ket{5}$, with an exception for $\ket{5}\ket{6}$ subgroup (1.06, 1.06, 1.03). This means that the horizontal-top struts are least sensitive and horizontal-bottom struts are the most sensitive to a change in $\epsilon$. In the case of BCC, we observe that the $\ket{1}\ket{2}$ strut subgroup shows high sensitivity to increase in $\epsilon$ (with growth factors of 1.25, 1.35, 1.52) and $\ket{6}\ket{7}$ subgroup show very low sensitivity (with growth factors of $\sim$0, $\sim$0, 0.9). This means that the horizontal-top struts of BCC demonstrate an overkill, and remaining (middle eight) struts are enough to convect the heat out. Earlier, Batikh-Fradin-Moreno \cite{batikh2025computational} observed a similar phenomenon in their CFD studies for a BCC lattice structure where they noticed that the heat extraction is remarkably insufficient at its top end; however, their study had used coolant-filled struts (unlike the solid struts in our case) with an elliptic cross-section (ellipticity ratio 3, ref. Fig. 23 in \cite{batikh2025computational}). The trends in the case of variation of $\alpha$ offers a more nuanced view. A step increase of 0.1 of $\alpha$ from 0.1 to 0.4, in the case of simple cubic, increases $\bar{\Theta}^{*}$ with a growth factor of 1.46, 1.38, 1.20 for $\ket{1}\ket{2}$, 1.48, 1.40, 1.26 for $\ket{1}\ket{5}$, and 1.37, 1.40, 1.27 for $\ket{5}\ket{6}$ strut subgroup, whereas for BCC, the growth factors are 1.34, 1.27, 1.13 for $\ket{6}\ket{7}$ struts and 1.10, 1.15, 1.09 for $\ket{1}\ket{2}$ strut subgroup. Note that the horizontal-top struts for BCC are more sensitive to a variation in $\alpha$ than in $\epsilon$, which means that $\alpha$ could be deemed as an indispensable design variable in investigating the thermal conduction-convection for BCC topology; particularly when the sensitivity of $\bar{\Theta}^{*}$ pervades throughout the lattice instead of being lumped together in one part. It should be noted that Yang \textit{et al.} \cite{yang2018thermal} also observed a decline, of about 59\% in the effective thermal conductivity values, when $\alpha$ (for both spherical and cubic nodes) is increased from 1 to 4 for a fixed porosity, in their CFD simulations, however the sensitivity analysis of $\alpha$ across different locations of the lattice structure (a microfoam) was not carried out. \newline

\noindent Fig.~\ref{fig:fig1}(c) records the variation of $\bar{\Theta}^{*}$ against $s/l_e$ for different $K$ and $H$ values. The range of $K$ from 0.1 to 2.5 and $H$ from 0.1 to 5.0 is taken to represent the experimental scenarios where the thermal conductivities and convective heat coefficients in the junctions can be higher than struts by a factor up to 3 and 5, respectively (citation). For a simple cubic topology, as $K$ increases from 0.1 to 2.5, $\bar{\Theta}^{*}$ decreases and the (maximum) width of band which is made by dashed lines is approximately 0.23 for $\ket{1}\ket{2}$, 0.07 for $\ket{1}\ket{5}$, and 0.17 for $\ket{5}\ket{6}$ strut subgroups. Whereas for BCC, the band has a width of 0.08 for $\ket{1}\ket{2}$, 0.05 for $\ket{1}\ket{5}$, $\ket{5}\ket{6}$, and 0.17 for $\ket{6}\ket{7}$ strut subgroups. On the other hand, the variation of $H$ demonstrates much wider bands (shown by dotted lines in Fig.~\ref{fig:fig1}(c) to aid in visualization) across all the cases considered: for simple cubic, the maximum width is 0.81 for $\ket{1}\ket{2}$, 0.73 for $\ket{1}\ket{5}$, and 0.77 for $\ket{5}\ket{6}$ strut subgroups; for BCC, the maximum width is 0.8 for $\ket{1}\ket{2}$, 0.72 for $\ket{1}\ket{5}$ and 0.59 for $\ket{5}\ket{6}$, and 0.60 for $\ket{6}\ket{7}$ strut subgroups. It is clear that variation in $H$ leads to a 9 to 15 times increase in the maximum width of the plotted $\bar{\Theta}^{*}$ bands when compared with the variation in $K$, with an exception for the horizontal-top struts in simple cubic where this ratio is 3.5 for horizontal-bottom and 4.5 for horizontal-top struts. This means that while the simple cubic horizontal-top and horizontal-bottom struts show comparable sensitivities for variation in $K$ and $H$, rest of the studied cases for simple cubic and BCC topologies highlight that $\bar{\Theta}^{*}$ is drastically higher in sensitivity to the variation in $H$ than $K$ by an order of magnitude. \newline

\begin{figure}
 \centering
\includegraphics[width=1.0\linewidth]{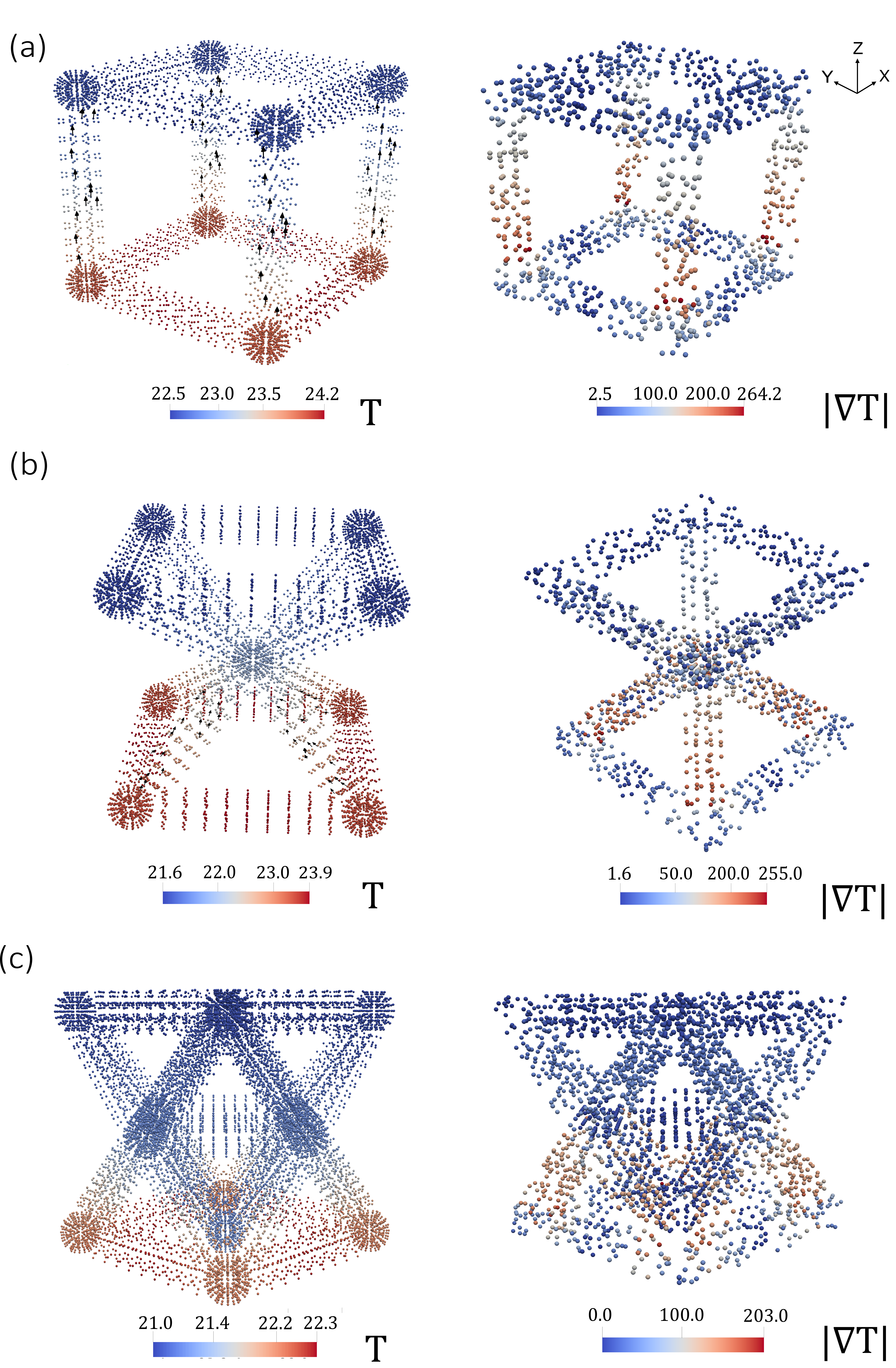}
\caption[XX]{Spatial distribution of temperature $T (^{\circ}C)$ and temperature gradient $\nabla T (^{\circ}C/m)$ for (a) cubic, (b) BCC, and (c) octet, unit cell topologies, with minimum and maximum values written above color bars. The color maps indicate the local values of the respective quantities. Blue and red denote lower and higher values, respectively. The coordinate-axis orientation is indicated in the top-right corner. Arrows shown point in the direction of decreasing temperature (omitted for highly dense pointcloud of octet).} 
\label{fig:fig3}    
\end{figure}

\noindent Fig.~\ref{fig:fig2} plots the variation of the variation of $\bar{\Theta}^{*}$ against $s/l_e$ for an octet topology when $\epsilon$, $\alpha$, $K$ and $H$ are varied. Strut subgroup $\ket{5}\ket{6}$ with growth factors 1.14, 1.18, and 1.25 is the least sensitive and strut subgroup $\ket{10}\ket{11}$ with growth factors 3.93, 1.56, 1.22 is the most sensitive, when $\epsilon$ is reduced from 0.10 to 0.04 by a step change of 0.02. In the case of decreasing $\alpha$ by a step of 0.1, strut subgroup $\ket{1}\ket{2}$ is the most sensitive with a growth factor of 1.31, 1.06 and strut subgroup $\ket{6}\ket{7}$ is the least sensitive with a group factor of 1.14, 0.93. The case of varying $K$ and $H$ is best understood by the maximum width of the $\bar{\Theta}^{*}$ bands: in (a), the width is 0.01, 0.04, 0.01, 0.03 when varying $K$ and 0.06, 0.19, 0.16, 0.17 when varying $H$; in (b), the width is 0.13, 0.13, 0.15, 0.15 when varying $K$ and 0.62, 0.65, 0.41, 0.65 when varying $H$ (at $s/l_{e} = 1$). Reminiscent of the simple cubic and BCC results, the $\bar{\Theta}^{*}$ values are an order of magnitude more sensitive to $H$ than to $K$. \newline                  

\noindent Fig.~\ref{fig:fig3} shows the point cloud data for the temperature and temperature gradient map in all three topologies (~\ref{fig:fig3}(a): cubic, ~\ref{fig:fig3}(b): BCC, ~\ref{fig:fig3}(c): octet). The key feature among all three topologies is that the temperature gradient is globally the highest for each topology at the intersection of struts (subgroup $\ket{3}\ket{7}$ for simple cubic, subgroup $\ket{3}\ket{5}$ for BCC, subgroup $\ket{3}\ket{8}$ for octet) which are in intersection with the base spherical junctions. The range of temperature gradient has its maximum equal to 264.2 for simple cubic, 255.0 for BCC, and 203.0 for octet topologies, and the dark red - light red region is where these values are the highest (correspondingly, in temperature heat maps these regions are shown with black arrows pointing towards the direction of decreasing temperature). This points out a subtle trend that increasing connectivity (proportional to $M$ struts) and branching (proportional to $Z=2N/M$ average coordination number) in a topology (octet being the highest with $(M,Z)=(40,5.7)$ and simple cubic being the lowest with $(M,Z)=(12,3)$ struts) decreases the maximum value of the corresponding temperature gradient observed in the topology. A recent study by Anwajler \cite{anwajler2026additively} experimentally measured effective thermal conductivities for different topologies under bottom-to-top heat transfer, and found that octet has 23.5\% lower temperature gradient than BCC (ref. Table 4 in \cite{anwajler2026additively}), which is closer to 20.4\% observed here, noting that in their experiment, temperature was kept constant as opposed to input power $\mathcal{P}$ in the base. \newline    

\noindent This demonstrates two takeaways. First is that the convective heat coefficient ratio of junctions to struts is a crucial design variable which yields greater sensitivity to the values of $\bar{\Theta}^{*}$ and careful selection of step changes in $\epsilon$ can aid the designer to expect a noticeable sensitivity delocalized throughout the lattice. Second is that the connectivity and branching of a topology is another crucial design variable and higher branching plus connectivity leads to a decrease in the value of maximum temperature gradient (for fixed $\mathcal{P}$). \newline            

Next, we consider the case when the ambient fluid velocity $U > 0$ to ask the following question: for a unit cell lattice composed of 15 maximum possible junctions (eight corners, six face centers, and one body center), which lattice topology $\mathcal{G}$ maintains the smallest average temperature in the prescribed struts without consuming too much fan power? The objective function we use to investigate this is
\begin{equation}\label{eq:obj}
    J = \lambda \frac{\Delta T_{b}}{\Delta T_{0}} + (1-\lambda) \frac{P_{\mathrm{fan}}}{P_{0}}
\end{equation}
where $0<\lambda<1$ is a dimensionless weighing factor which prioritizes between minimizing the normalized average temperature rise in prescribed struts $\frac{\overline{T}_{b}-T_{\infty}}{T_{0}-T_{\infty}}$ ($\lambda \to 1$) and minimizing the normalized required fan power $\frac{P_{\mathrm{fan}}}{P_{0}}$ ($\lambda \to 0$), for carefully chosen values of $T_{0}$ and $P_{0}$ for a reference lattice. \newline 

\noindent For the sake of a faster implementation routine, instead of solving conduction-convection in 3D (\eqref{eq:cond-conv_struts}-\eqref{eq:cond-conv_junctions}), we consider a 1D fin equation averaged across the cross-section of struts 
\begin{equation}
    -k_{s} (\pi R^{2}) \theta''_{e} + h_{e} (2 \pi R) \theta_{e} = \frac{\mathcal{P}_{e}}{l_{e}}
\end{equation}
where the derivative is w.r.t. $s \in [0,l_{e}]$ and by assuming $h_{e}$ to be constant for each strut we get
\begin{equation}\label{eq:oned_fin}
\theta_{e}(s) = \theta_{p} + (\theta_{e,L}-\theta_{p}) \frac{\sinh{[m_{e}(l_{e}-s)]}}{\sinh({m_{e}l_{e})}} + (\theta_{e,R}-\theta_{p}) \frac{\sinh{(m_{e} s)}}{\sinh{(m_{e}l_{e})}} 
\end{equation}
where $\theta_{p}=\frac{P_{e}}{h_{e}l_{e}2\pi R}$, $m^{2}_{e}=\frac{4h_{e}}{k_{s}d}$, $\theta_{L}$, $\theta_{S}$ are temperature of left and right end of the strut. Upon integrating \eqref{eq:oned_fin}, we get
\begin{equation}\label{eq:average_theta_e}
    \bar{\theta}_{e} = \frac{\tanh{(m_{e}l_{e}/2)}}{m_{e}l_{e}}(\theta_{e,L}+\theta_{e,R}) + \frac{\mathcal{P}_{e}}{k_{s}A m^{2}_{e}l_{e}}(1-2\frac{\tanh{(m_{e}l_{e}/2)}}{m_{e}l_{e}})
\end{equation}
which leads us to define the average temperature of the prescribed struts 
\begin{equation}\label{eq:delta_T_b}
    \Delta T_{b} = \overline{T}_{b}-T_{\infty}=\frac{\Sigma_{e \in \mathcal{E}_{Q}} l_{e} \overline{\theta}_{e}}{\Sigma_{e \in \mathcal{E}_{Q}} l_{e}} 
\end{equation}
used in Eq. \eqref{eq:obj}. The fan power $P_{\mathrm{fan}}$ in \eqref{eq:obj} is given by
\begin{equation}\label{eq:power_fan}
    P_{\mathrm{fan}} = \left(\frac{\mu_{f}}{\kappa} U + \rho_{f} \beta_{f} U^{2}  \right) \frac{UL^{3}}{\eta_{f}}
\end{equation}
where the term in parentheses is pressure drop across the unit cell given by Darcy-Forchheimer fluid flow model \cite{ehlers2022darcy} (a sum of viscous and inertial forces), $\kappa$ governs the ease of fluid to pass through the lattice, $\beta_{f}$ governs the strength of inertial losses, and $\eta_{f}$ is the efficiency of fan. The additive decomposition of $h_{e}$ $(h_{e}=h_{\mathrm{bg}}+ \bar{h})$ into background convective effects and surface-averaged convective coefficient is discussed in Sec. 3 of Supplementary. \newline

\noindent We are interested primarily to use an optimization routine (see Supplementary Algorithm 1) to find the optimal lattice topology $\mathcal{G}$ against the corresponding values of cooling efficiency $\eta_{\mathrm{cool}} = 1- \frac{\Delta T_{b}}{\Delta T_{0}}$ and normalized power input for the fan $\Pi_{\mathrm{pump}}=\frac{P_{\mathrm{fan}}}{P_{0}}$. \newline
% Consider 15 possible sites in a cube - 8 corners, six face centres, and one body centre - which leads to 4698 possible lattices in total. Let $U$ be the air velocity along $z$.

% A Darcy-Forchheimer \emph{screening proxy} supplies the pressure loss,
% \begin{equation}
%  \frac{\Delta p}{L}=\frac{\mu_f U}{\mathcal K}
%  +\rho_f\beta_FU^2,\qquad
%  P_{fan}=\frac{\Delta p\,UL^2}{\eta_f}.
% \end{equation}
% The hydraulic coefficients are made geometry-dependent through a dimensionless multiplier $M$:
% \begin{equation}
%  \begin{gathered}
%  \mathcal K=\frac{L^2\phi^3}{C_K M f_s^2},\qquad
%  \beta_F=\frac{C_F M f_s}{L\phi^3},\\
%  M=(1+c_A A_{\rm proj}/L^2)(1+c_\gamma D_z),\\
%  D_z=\frac1{|\mathcal{E}|}\sum_{e\in \mathcal{E}}(\hat{\bm n}_e\cdot\hat{\bm z})^2,\\
%  A_{\rm proj}=\sum_{e\in \mathcal{E}}d\ell_e|\sin\gamma_e|+N_n\pi a^2.
%  \end{gathered}
% \end{equation}

% Thus, at fixed geometry, $P_{fan}\sim U^2$ in the viscous regime and $P_{fan}\sim U^3$ when inertial losses dominate. The coefficients $C_K,C_F,c_A,c_\gamma$ are adjustable proxies, \emph{not} measured permeability or flow tortuosity; no minor-loss term is added.
\begin{figure}
 \centering
\includegraphics[width=1.0\linewidth]{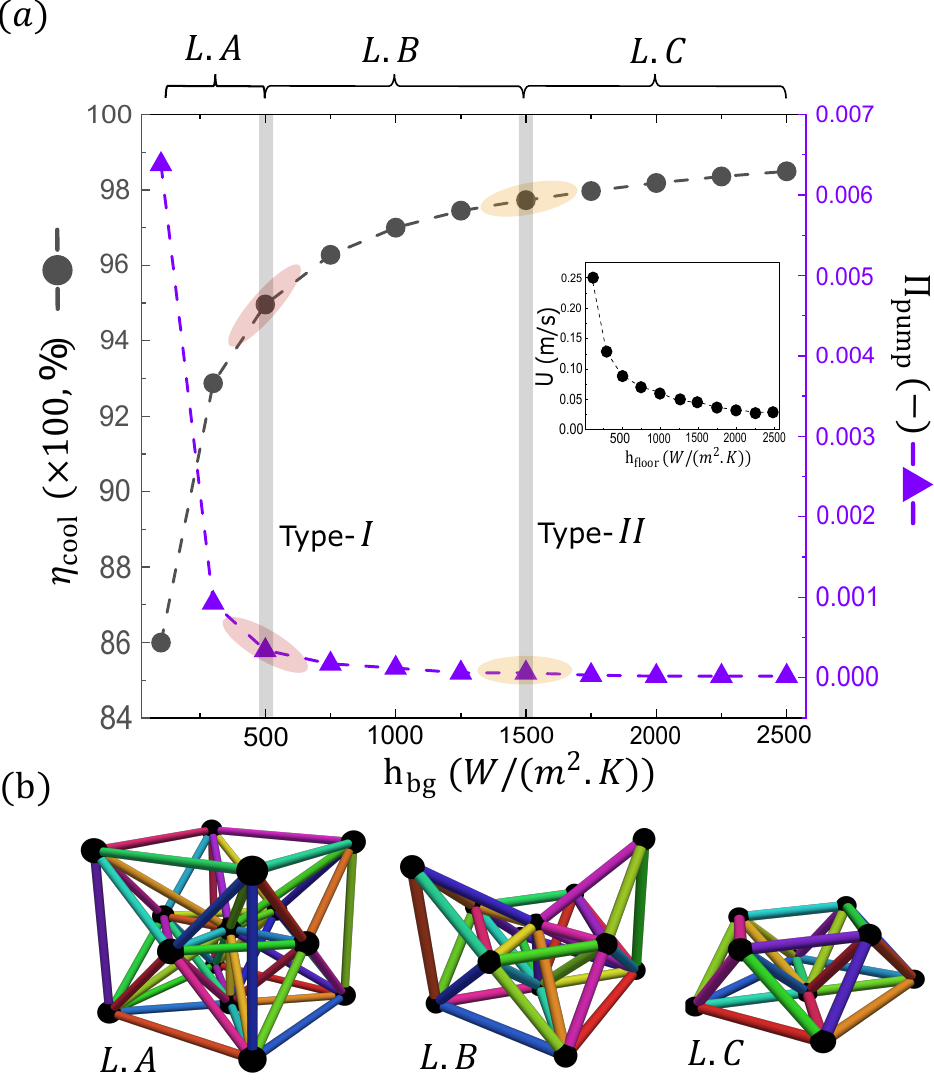}
\caption[XX]{(a) Plot of cooling efficiency $\eta_{\mathrm{cool}}$ and pumping cost $\Pi_{\mathrm{pump}}$ versus $h_{\mathrm{bg}}$ (inset shows the variation of optimized $U$ versus $h_{\mathrm{bg}}$). (b) As $h_{\mathrm{bg}}$ increases, the most optimized lattice topology changes from L.A to L.C through the transition observed in Type-I and Type-II bands. The colors for lattice are meant to aid in 3D visualization. Yellow and gray ellipses qualitatively demonstrate sensitivity values.} 
\label{fig:fig4}    
\end{figure}
% A weight $0<\lambda<1$ selects one design on the feasible trade-off:
% \begin{equation}
%  \boxed{
%  \begin{aligned}
%  J_{\lambda}(\G,d,U)
%  &=\lambda\frac{\Delta T_b}{\Delta T_0}
%  +(1-\lambda)\frac{P_{fan}}{P_0}\\
%  &=\lambda(1-X/100)+(1-\lambda)Y.
%  \end{aligned}
%  }
% \end{equation}
% The constrained search is
% \begin{equation}
%  \begin{gathered}
%  \min_{\mathcal{G},d,U}\ J_\lambda(\G,d,U),\qquad
%  d_{\min}\le d\le d_{\max},\\
%  U_{\min}\le U\le U_{\max},\qquad
%  f_s\le f_{s,\max},\quad \ell_e>0,
%  \end{gathered}
% \end{equation}
% subject to heated-base connectivity.

\noindent Fig.~\ref{fig:fig4}(a) shows the variation of cooling efficiency and pumping cost as $h_{\mathrm{bg}}$ increases. Here, cooling efficiency is defined w.r.t. percentage reduction in the temperature rise relative to $\Delta T_{0}$ and the trend is obtained that of an asymptotic nature, with significant improvement from 86\% to 96\% when $h_{\mathrm{bg}}$ is increased from 100 to 500 $W/m^{2} K$, followed by diminishing returns in temperature reduction further (100\% limit refers to the case when $\overline{T}_{b}$ approaches $T_{\infty}$). The cost of pumping $\Pi_{\mathrm{pump}} \sim$ $a \, U^{2} + b \, U^{3}$ where $a=0.01331, b=0.33106$ (here, $a$ and $b$ signify viscous and inertial losses respectively) and there is sharp decline from 0.0064 towards 0.00002 (see Eq. \eqref{eq:power_fan}); the optimal $U$ decreases as $h_{\mathrm{bg}}$ increases. \newline 

\noindent The range of $h_{\mathrm{bg}}$ also decides which topology $\mathcal{G}$ is the most optimal lattice (Fig.~\ref{fig:fig4}(b)): for $100<h_{\mathrm{bg}}<500$, it is the lattice (L.A) with $(M,N,Z,C) =  (53,14,7.57,40)$; for $500<h_{\mathrm{bg}}<1250$, it is the lattice (L.B) with $(M,N,Z,C) =  (41, 12, 6.83, 30)$; for $1250<h_{\mathrm{bg}}<2500$, it is the lattice (L.C) with $(M,N,Z,C) =  (24, 9, 5.33, 16)$, where $C=M-N+1$ refers to the number of independent graph cycles. Across the three optimal topologies, the change in $\eta_{\mathrm{cool}}$ and $\Pi_{\mathrm{fan}}$ is $(+8.99\%,-12.95)$ for lattice L.A, $(+2.74\%,-0.65)$ for lattice L.B, and $(+0.67\%,-0.092)$ for lattice L.C. It is worth noting that the comparatively small reduction (0.5\%) in $\Pi_{\mathrm{fan}}$ (with 0.02\% increase in $\eta_{\mathrm{cool}}$) from $h_{\mathrm{bg}}=1750$ to $1500 \, W/(m^2.K)$   contrasts with the larger changes 4.6\% and ~1.32\%, respectively, from $h_{\mathrm{bg}}=750$ to $500 \, W/(m^2.K)$ (shown by the light yellow ellipses in Fig. \ref{fig:fig4}(a)). Nevertheless, both regions admit transitions towards simpler lattice topologies with reduced connectivity $(M,N)$ and branching $(Z,C)$. \newline

\noindent Let us now define first derivative of $\eta_{\mathrm{cool}}$ and $\Pi_{\mathrm{fan}}$ w.r.t. $h_{\mathrm{bg}}$ as $S_{\eta}$ and $S_{\Pi}$, respectively. In the limiting case of $m_{e}l_{e} \gg 1$ (strong convection) in Eq. \eqref{eq:average_theta_e},  $\bar{\theta}_{e} \sim \frac{\mathcal{P}_{e}}{h_{e}A}$. This gives us, from Eq. \eqref{eq:delta_T_b}, $\Delta T_{b} \sim \frac{1}{A(h_{\mathrm{bg}}+\bar{h})}$, and thus, $S_{\eta} \sim (h_{\mathrm{bg}}+\bar{h})^{-2}$. Differentiating Eq. \eqref{eq:power_fan} w.r.t. $h_{\mathrm{bg}}$ gives us $(2a U + 3a U^{2})\frac{dU}{dh_{\mathrm{bg}}}$. The ratio of (local) sensitivity values at $h_{\mathrm{bg}}=$ 500 and 1500 $W/(m^2.K)$ is given by $S_{\eta}^{I}/S_{\eta}^{II}$ which is 7.83, closer to the estimate by the scaling relation 7.94 (at $\bar{h}=50$). Similarly, the ratio $S_{\Pi}^{I}/S_{\Pi}^{II}$ at $h_{\mathrm{bg}}=$ 500 and 1500 $W/(m^2.K)$ is 32.35. This implies that Type-II band at the optimal topology transition (see vertical gray bands in Fig. \ref{fig:fig4}) witness nearly 8 times reduction in $S_{\eta}$ and 32 times reduction in $S_{\Pi}$ in comparison with Type-I band.  \newline 

\noindent The industrial utility of Type-I and Type-II bands, introduced above, is apparent upon adopting a hypothetical scenario when this unit cell based heat sink system is deployed in, say, a data center. The power usage effectiveness (PUE) in a data center is the ratio of net power incurred by fan, background, and IT equipment relative to the IT equipment ($\mathrm{PUE}=\frac{P_{\mathrm{fan}}+P_{\mathrm{bg}}+P_{\mathrm{IT}}}{P_{\mathrm{fan}}}$). At fixed IT power with $N$ equivalent cooling units (power $P_{0}$ for each), $S_{\mathrm{PUE}}=\frac{d(\mathrm{PUE})}{dh_{\mathrm{bg}}} \sim \frac{N P_{0}}{P_{\mathrm{IT}}}S_{\mathrm{II}} + \frac{1}{P_{\mathrm{IT}}}\frac{dP_{\mathrm{bg}}}{dh_{\mathrm{bg}}}$. Increasing $h_{\mathrm{bg}}$ (for Type-I, this leads to L.B and for Type-II to L.C topology) improves $\mathrm{PUE}$ when $S_{\mathrm{PUE}}<0$, which gives us $\frac{dP_{\mathrm{bg}}}{dh_{\mathrm{bg}}} < N P_{0} |S_{\Pi}|$. One can define $\mathcal{B}=\frac{1}{NP_{0}} \frac{dP_{\mathrm{bg}}}{dh_{\mathrm{bg}}}$ such that the condition to improving $\mathrm{PUE}$ is given by $\mathcal{B} <  |S_{\Pi}|$. This gives us three regimes: (i) $\mathcal{B}<|S_{\Pi}^{II}|$: both Type-I and Type-II lattice topologies improve PUE; (ii) $|S_{\Pi}^{II}|<\mathcal{B}<|S_{\Pi}^{I}|$: Type-I topologies improve while Type-II topologies worsens PUE; (iii) $\mathcal{B}>|S_{\Pi}^{I}|$: both Type-I and Type-II lattice topologies worsen PUE. Here, $\mathcal{B}$ is defined as a marginal background cooling cost. \newline   

In this work, we provided a theoretical framework for solving a thermal conduction-convection problem (latter coupled with fluid flow) using graph embedded with junctions and struts, by first solving the conduction-convection equations using Steklov coupling operator to find temperature fields inside cylindrical struts and spherical junctions; the solution is obtained for simple cubic, BCC, and octet topologies considered in this work. Later, we couple an approximate version of this model with Darcy-Forchheimer fluid flow model to find the most optimal topology that achieves lowest average base temperature and lowest pumping cost for a fixed power input.  \newline 

\noindent In the case of no fluid flow, the first finding is that the scaled spherical junction radius $\alpha$ and convective heat coefficient at junction relative to struts $H$ are the two most important parameters which heavily influence the temperature distribution inside the lattice. The second finding is that larger branching (average coordination number) of topology leads to reduction in $|\nabla T|$ values. \newline

\noindent In the case of fluid flow, we distinguish two bands (Type-I and Type-II) governing transitions between optimal lattice topologies. The sensitivity values in Type-II band is found to be 8 times lower for cooling efficiency and 32 times lower for pumping cost in comparison with Type-I band. Finally, we demonstrate the utility of Type-I and Type-II topology transition bands in the context of a data center where this microlattice heat sink system (satisfying the model assumptions) is assumed to be installed: magnitude of marginal background cooling cost in comparison with Type-I and Type-II sensitivity values informs us with three regimes: each either improving or worsening (both uniformly worsening upon increase in the cost) the power usage effectiveness of the data center.    \newline 

\noindent \textit{Acknowledgements.} We wish to thank Prof. Angkur J.D. Shaikeea for introducing and formulating the microlattice heat sink problem, and for constant support throughout in helping the physical insights for topological heat sink satisfactorily reach at their present state. Initial discussion teased out from robust numerical simulations performed by Akanksh V. Patil during SURF internship and members of Kaushik-Ravi-Angkur seminar series (and follow-up conversations with Reo Y., Mayank R., and Dr Sthavishtha R.B. in Gates-Thomas building) were very crucial. The author greatly benefited from pointers on: Kirchoff's equivalence suggested by Rishav Karki (on his visit from San Fransciso) and data center PUE metric suggested by Prof. Michael F. Howland (on his visit from MIT). Early theoretical underpinnings (especially the Steklov operator) of this work are attributed to a workshop on \href{https://www.crm.cat/fluid-dynamics-geometry-and-computer-science-in-interaction-exploration-of-new-horizons/}{Fluid Dynamics, Geometry, and Computer Science} (16-20 September 2024; notes \href{https://mathsandarchives.uk/wp-content/uploads/2024/11/barcelona-sept2024_nse.pdf}{here}) in Barcelona. \newline   

\noindent \textit{AI disclosure.} The calculations reported in the article are performed serially by hand on paper (and blackboard); the use of dynamically evolving AI technologies was restricted to assisting with the use of nTop 5.31.3 simulation and ParaView 6.2.1 3D plotting softwares; designing the optimization code; and performing (a useful subset of) comparative literature search.  

% In this letter we have demonstrated that thin-films, with thickness lower than a predictable critical film thickness $h_{f}$ can break apart, self-similarly, to form filaments. A linear stability analysis of an unstable moving contact line predicts the formation of features of  wavelength $\lambda_{cl}$, the size of which can be mapped to experimentally observed regular filament separation $\lambda_{f}$. 

% An overarching theme here is that of taking a biological observation (pitcher fluid filament formation) and employing synthetic materials (PEO and glycerol solution) to replicate the observation. The dynamics responsible for filaments are hidden in the finite-time singularity feature of thin-film PDE, amenable to analysis using functional analysis (Supplementary Figure 2). An open question related to Eq. \eqref{eq:thinfilm} (Supp. Note 3) is on proving if the solution of this equation for arbitrary set of initial datum leads to a finite-time singularity or not. This question is fundamentally in spirit with the unresolved Clay Millennium question pertaining Navier-Stokes equations \cite{fefferman}. Some ongoing attempts in this direction include computer-assisted proofs \cite{gomez2019computer} and physics informed neural networks \cite{wang2022self}; a comprehensive discussion is provided by \cite{sharma2022complexity}.  

\bibliography{apssamp}% Produces the bibliography via BibTeX.

\end{document}